\documentclass[aps,prb,reprint,superscriptaddress,floatfix]{revtex4-2}

\usepackage{amsmath}
\usepackage{amssymb}
\usepackage{amsfonts}
\usepackage{bm}
\usepackage{graphicx}
\usepackage{booktabs}
\usepackage{xcolor}
\usepackage[colorlinks=true,allcolors=blue]{hyperref}
\usepackage{braket}
\usepackage{breqn}
\usepackage{flushend}
\usepackage[normalem]{ulem}

\newcommand{\ii}{\mathrm{i}}
\newcommand{\dphi}{\Delta\phi}
\newcommand{\ggeo}{\gamma_{\mathrm{geo}}}
\newcommand{\Tr}{\operatorname{Tr}}

\makeatletter
\let\cat@comma@active\@empty
\makeatother

\begin{document}

\title{Enhanced Josephson diode effect from spin-configuration selection mechanism}
\author{Chang Xu}
\affiliation{Government Services and Big Data Management Bureau of Dawu County, Xiaogan 432800, China}
\author{Jiawei Yan}
\email{yanjw@mail.sim.ac.cn}
\affiliation{Shanghai Institute of Microsystem and Information Technology, Chinese Academy of Sciences, Shanghai 200050, China
}
\date{\today}

\begin{abstract}
We identify a spin-configuration selection mechanism that enhances the Josephson diode effect in an antiferromagnetically coupled double dot superconducting quantum interference device (SQUID).
Using a deep-subgap effective Hamiltonian, we show that Rashba spin-orbital coupling can generate triplet crossed Andreev reflection, which suppresses the critical current in the deep-singlet regime and can overcome the exchange splitting to stabilize a triplet-dominated ground state.
When SQUID-arm asymmetry and magnetic flux break inversion and time-reversal symmetries, the forward and reverse critical currents probe distinct singlet- and triplet-dominated spin configurations along a single gapped even-parity branch, with their triplet-weight contrast enhancing the diode efficiency.
This fixed-parity, intrabranch mechanism complements parity-branch selection [\href{https://arxiv.org/abs/2603.25558}{arXiv:2603.25558}], establishing many-body branch selection as a general route to Josephson diode enhancement.
\end{abstract}

\maketitle

\section{Introduction}
Quantum-dot Josephson junctions (QD JJs) provide an electrically tunable setting in which coherent Cooper-pair transport is governed by discrete Andreev states and electron correlations~\cite{doh2005tunable,vandam2006supercurrent,eichler2007evenodd,review1,martin2011josephson,defranceschi2010hybrid}.
In the local-moment regime of single-dot junctions, competition between Kondo screening and superconductivity drives a parity-changing $0$-$\pi$ transition: Kondo screening favors a singlet $0$ ground state, whereas suppression of screening by the superconducting gap can stabilize a doublet $\pi$ state~\cite{buitelaar2002quantum,siano2004josephson,luitz2012understanding,maurand2012firstorder,bargerbos2022singlet}.
The resulting changes in the current-phase relation (CPR) and supercurrent reversal across this transition demonstrate the sensitivity of Josephson transport to the many-body ground state~\cite{jorgensen2007critical,Zonda:2015aa,kadlecova2019practical,janis2021manybodyperturbation}.

Extending the junction to a double quantum dot (DQD) introduces additional spatial and spin degrees of freedom: in the even-parity $(1,1)$ charge configuration (one electron on each dot), the system can form either a singlet or a triplet state with distinct transport signatures~\cite{choi2001double,probst2016signatures,PhysRevB.102.220505}.
When connected in parallel as shown in Fig.~\ref{fig:device}(a), the two dots form a nanoscale superconducting quantum interference device (SQUID), enabling flux control of coherent pair transport~\cite{pan2006control}.
In this geometry, crossed Andreev reflection (CAR) splits a Cooper pair between the dots and directly accesses the $(1,1)$ spin manifold~\cite{recher2001andreev,deacon2015cooper}.
The interplay of this nonlocal channel with local pair transfer and interdot exchange links spin correlations to Josephson interference, establishing DQD SQUIDs as a minimal platform for controlling the supercurrent via many-body spin states.

Breaking both time-reversal and spatial inversion symmetries in a JJ can produce a nonreciprocal CPR, with unequal forward and reverse critical currents ($I_c^+\neq I_c^-$), a phenomenon known as the Josephson diode effect (JDE)~\cite{nadeem2023superconducting}.
The JDE and related superconducting diode phenomena have been observed experimentally across diverse platforms~\cite{ando2020observation,baumgartner2022rectification,pal2022josephson,wu2022fieldfree}, while theoretical studies have established general Josephson-diode mechanisms and explored tuning via gate voltages, magnetic fields, and spin-orbit coupling (SOC)~\cite{davydova2022universal,zhang2022general,cheng2023josephson,debnath2024gate}.
Specifically in SQUID geometries, experiments have reported gate-tunable supercurrents with signatures of Cooper-pair splitting and spin- and orbital-state dependence~\cite{deacon2015cooper,estrada2018supercurrent,PhysRevB.102.220505,debbarma2022josephson,debbarma2023josephson}.
On the theory side, a diode response has been predicted from nonsinusoidal and multiterminal interference effects~\cite{souto2022josephson,takeuchi2025superconducting} and from non-Hermitian dissipation~\cite{zhai2026reservoir,qi2025nonhermitian}.
Recently, a many-body mechanism for enhancing the JDE in the DQD SQUID geometry was reported by one of the authors~\cite{zhang2026many}: the forward and reverse critical currents are selected from different fermion-parity branches across a $0$-$\pi$ boundary, with nonlocal Cooper-pair tunneling stabilizing this enhancement over a broad parameter range.

This raises a natural question: can an analogous state-selection mechanism enhance the JDE within a fixed fermion-parity sector by exploiting the singlet and triplet configurations of the $(1,1)$ manifold?
SOC provides a promising way to achieve such control by rotating electron spins during dot-lead tunneling, which enables triplet CAR correlations in Cooper-pair splitters~\cite{wang2022singlet,wang2023triplet}.
In particular, when the two electrons of a split Cooper pair undergo unequal spin rotations on different dot-lead links, the nonlocal pair acquires a triplet component.
For an interacting SQUID, however, it remains to be established how such relative link rotations combine with two-lead interference to govern the singlet-triplet CAR amplitudes and the phase-dependent ground-state spin, and whether the resulting spin evolution can enhance the diode response without a parity-changing transition.

In this work, we address these questions in an antiferromagnetically coupled DQD SQUID using a deep-subgap effective Hamiltonian.
We show that relative SOC applies unequal rotations and generates a triplet CAR component that, in the deep-singlet regime, reduces the singlet CAR weight and suppresses the critical current while leaving the ground state singlet dominated.
For symmetric lead coupling at particle-hole symmetry, the energy gain induced by SOC at $\dphi=\pi$ can exceed the antiferromagnetic exchange splitting, driving a phase-controlled singlet-triplet crossing within the even-parity sector into a triplet-dominated ground state.
Importantly, when unequal SQUID arms and an applied magnetic flux break spatial inversion and time-reversal symmetries, the forward and reverse critical currents sample distinct spin configurations along a single gapped even-parity ground-state branch, with the diode efficiency enhancing where the triplet-weight contrast $C_T$ between the two critical-current phases is largest.
This intrabranch spin-configuration selection extends our many-body selection picture to fixed parity and complements the parity-branch mechanism of Ref.~\cite{zhang2026many}.

The rest of the article is organized as follows.
Section~\ref{sec:model} introduces the microscopic model and derives the low-energy effective Hamiltonian along with its singlet-triplet CAR structure.
Section~\ref{sec:numerical} presents numerical results for the deep-singlet regime, the singlet-triplet crossover, and the spin-configuration enhanced Josephson diode response.
Section~\ref{sec:conclusions} summarizes our conclusions.
Appendices~\ref{appendix:selfenergy} and~\ref{appendix:derivation} provide detailed derivations of the effective Hamiltonian and the CAR spin weights, respectively.

\section{Model}
\label{sec:model}

\subsection{Microscopic Hamiltonian}
\label{subsec:microscopic}

\begin{figure}
\centering
\includegraphics[width=\linewidth]{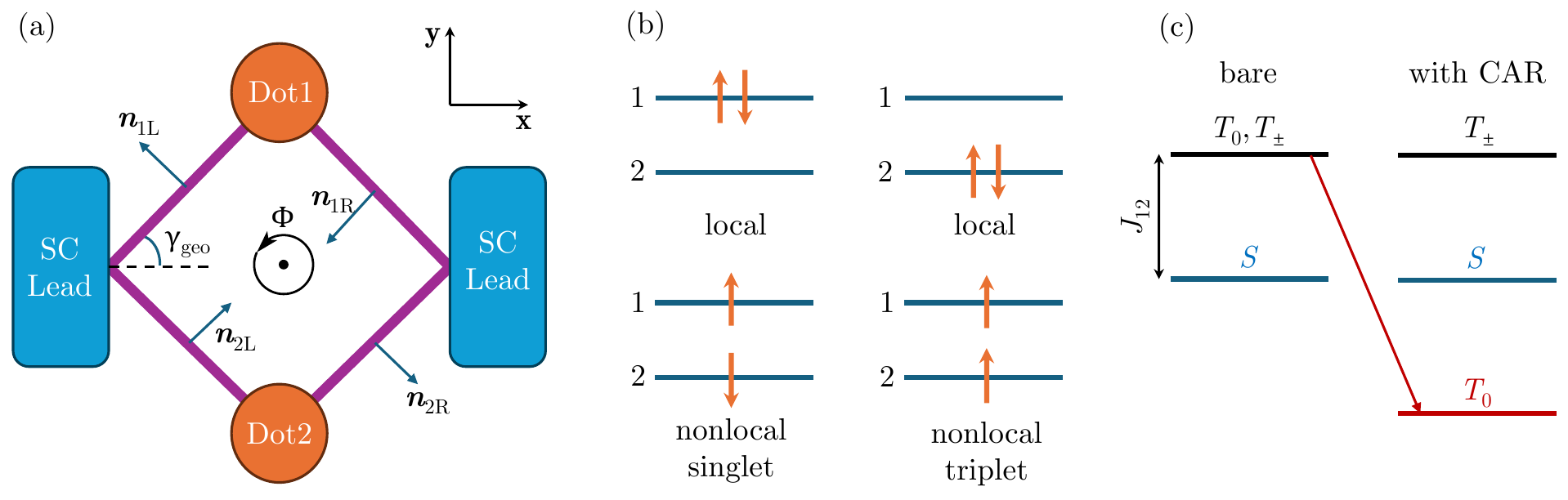}
\caption{Device geometry, pair-transfer channels, and proximity shifts. (a) Double-dot SQUID threaded by flux $\Phi$. The arrows labeled $\bm n_{i\alpha}$ indicate the Rashba rotation axes. (b) Local Andreev reflection transfers both electrons of a Cooper pair to the same dot, preserving the singlet; crossed Andreev reflection (CAR) instead splits the pair between the dots, which then acquires both singlet and triplet components under relative SOC. (c) At $\dphi=\pi$ with equal left and right CAR rates, virtual coupling to $(0,0)$ and $(2,2)$ lowers the $T_0$-derived level, while the singlet and $T_\pm$ levels stay at their bare energies.}
\label{fig:device}
\end{figure}

We consider a SQUID comprising two quantum dots connected in parallel between two conventional superconducting leads, as illustrated in Fig.~\ref{fig:device} (a).
The microscopic Hamiltonian separates into the dot, lead, and tunneling hybridization contributions,
\begin{equation}
    \hat{H}=\hat{H}_{\mathrm{dots}}+\hat{H}_{\mathrm{leads}}+\hat{H}_{\mathrm{hyb}}.
    \label{eq:H_total}
\end{equation}
The three contributions are explicitly given by
\begin{subequations}
\label{eq:H_explicit}
\begin{align}
\hat{H}_{\mathrm{dots}}={}&
\sum_{i\sigma}\varepsilon_i \hat d_{i\sigma}^{\dagger}\hat d_{i\sigma}
+\sum_i U_i \hat d_{i\uparrow}^{\dagger}\hat d_{i\uparrow}
\hat d_{i\downarrow}^{\dagger}\hat d_{i\downarrow}
+J_{12}\hat{\bm S}_1\cdot\hat{\bm S}_2,
\label{eq:H_dots}\\
\hat H_{\mathrm{leads}}={}&
\sum_{\alpha k\sigma}\xi_{\alpha k}
\hat c_{\alpha k\sigma}^{\dagger}\hat c_{\alpha k\sigma}\nonumber\\
&-\sum_{\alpha k}\left(
\Delta_{\mathrm{sc}}e^{\ii\phi_\alpha}
\hat c_{\alpha k\uparrow}^{\dagger}\hat c_{\alpha,-k\downarrow}^{\dagger}
+\mathrm{H.c.}\right),
\label{eq:H_leads}\\
\hat H_{\mathrm{hyb}}={}&
-\sum_{i\alpha,k}\sum_{\sigma\sigma'}
\hat d_{i\sigma}^\dagger (\tilde t_{i\alpha})_{\sigma\sigma'}
\hat c_{\alpha k\sigma'}+\mathrm{H.c.}
\label{eq:H_T}
\end{align}
\end{subequations}
Here, $i=1,2$ and $\alpha=L,R$ label the dots and leads, respectively. 
For the dots, $\varepsilon_i$, $U_i$, and $J_{12}>0$ are the on-site energy, the Coulomb repulsion, and the antiferromagnetic interdot exchange, respectively.
$\hat d_{i\sigma}^{\dagger}$ ($\hat d_{i\sigma}$) creates (annihilates) an electron with spin $\sigma=\uparrow,\downarrow$, and $\hat{\bm S}_i=\frac{1}{2}\sum_{\sigma,\sigma'}\hat d_{i\sigma}^{\dagger}\bm\sigma_{\sigma\sigma'}\hat d_{i\sigma'}$ is the dot spin operator, with $\bm\sigma=(\sigma_x,\sigma_y,\sigma_z)$ the Pauli matrices.
For the spin-singlet BCS leads, $\hat c_{\alpha k\sigma}^{\dagger}$ ($\hat c_{\alpha k\sigma}$) creates (annihilates) an electron with wave vector $\bm k$ and spin $\sigma$ in lead $\alpha$; $\xi_{\alpha k}$ is its normal-state energy.
Both leads share the same gap amplitude $\Delta_{\mathrm{sc}}$, and $\phi_\alpha$ is the condensate phase of lead $\alpha$. 
We adopt the symmetric gauge $\phi_L=+\dphi/2$ and $\phi_R=-\dphi/2$, with $\dphi=\phi_L-\phi_R$.
In the following, we use `hat' for operators, and `tilde' for quantities in the spin space.

The tunneling matrix $\tilde t_{i\alpha}=t^0_{i\alpha}e^{\ii\theta_{i\alpha}}\tilde U_{i\alpha}$ consists of an amplitude $t^0_{i\alpha}$, a Peierls phase $\theta_{i\alpha}$ due to the magnetic flux $\Phi$ threading the ring, and an $SU(2)$ spin rotation $\tilde U_{i\alpha}$ due to Rashba spin-orbit coupling (SOC).
The electron Peierls phases obey the flux constraint $(\theta_{1L}-\theta_{2L})-(\theta_{1R}-\theta_{2R})=\pi\Phi/\Phi_0$, with $\Phi_0=h/(2e)$ the superconducting flux quantum~\cite{pan2006control,zhang2026many}.
We choose a gauge that distributes the flux symmetrically, $\theta_{1L}=-\theta_{2L}=+\pi\Phi/(4\Phi_0)$ and $\theta_{1R}=-\theta_{2R}=-\pi\Phi/(4\Phi_0)$.
Consequently, $\theta_{1\alpha}+\theta_{2\alpha}=0$ for both leads.
The SOC-induced spin rotation reads~\cite{droste2012josephson,PhysRevB.64.024426,sun2005quantum,sun2006bias,chi2006spin,pan2011spin,chi2024supercurrent}
\begin{equation}
    \tilde U_{i\alpha}=\exp(\ii \bm A_{i\alpha}\cdot \bm\sigma)
    =\cos\vartheta_{i\alpha} \sigma_0+\ii\sin\vartheta_{i\alpha} \bm n_{i\alpha}\cdot\bm\sigma ,
\end{equation}
where $\sigma_0$ is the identity and $\bm A_{i\alpha}=\vartheta_{i\alpha}\bm n_{i\alpha}$ specifies the SOC angle $\vartheta_{i\alpha}$ and unit axis $\bm n_{i\alpha}$.
The second equality follows from $(\bm n_{i\alpha}\cdot\bm\sigma)^2=\sigma_0$. 
For Rashba SOC arising from inversion asymmetry along $\hat{\bm z}$, the axis is $\bm n_{i\alpha}=\hat{\bm z}\times\hat{\bm r}_{i\alpha}$, with $\hat{\bm r}_{i\alpha}$ the unit vector along the link, and $\vartheta_{i\alpha}$ is set by the SOC strength and link length~\cite{PhysRevB.64.024426,sun2005quantum,sun2006bias}. We take $\vartheta_{i\alpha}=\vartheta$ on all links and define $\ggeo$ as the angle between $\hat{\bm x}$ and $\hat{\bm r}_{1L}$, see Fig.~\ref{fig:device}(a).

The angle $\ggeo$ sets the offset between the spin-rotation axes of two links joined at the same lead.
For $\ggeo=0$, the two links are collinear along $\hat{\bm x}$, so the rotation axes coincide, $\bm n_{1\alpha}=\bm n_{2\alpha}$, giving $\tilde U_{1\alpha}=\tilde U_{2\alpha}$: both electrons undergo the same rotation, a configuration we refer to as \emph{common} SOC. 
For $\ggeo\neq0$, $\bm n_{1\alpha}\neq\bm n_{2\alpha}$, giving $\tilde U_{1\alpha}\neq \tilde U_{2\alpha}$, which we refer to as \emph{relative} SOC. This distinction determines the spin structure of the induced nonlocal pairing, as discussed below.

\subsection{Effective Hamiltonian and low-energy spin basis}\label{subsec:eff_Ham}

We focus on the subgap regime, where the relevant dot excitation energies, tunnel hybridizations, and $k_BT$ lie well below the quasiparticle threshold $\Delta_{\mathrm{sc}}$ of the leads.
The effective Hamiltonian of Eq.~\eqref{eq:H_total} in this case takes the form (see Appendix~\ref{appendix:selfenergy} for details)
\begin{equation}
\hat H_{\mathrm{eff}}=\hat H_{\mathrm{dots}}+\hat H_{\mathrm{pair}},
\label{eq:Heff}
\end{equation}
where $\hat H_{\mathrm{dots}}$ is given by Eq.~\eqref{eq:H_dots} and the induced pair term reads
\begin{equation}
\hat H_{\mathrm{pair}}=-\frac12\sum_{ij,\sigma\sigma'}
\left[\Delta_{ij,\sigma\sigma'}
\hat d_{i\sigma}^{\dagger}\hat d_{j\sigma'}^{\dagger}
+\mathrm{H.c.}\right].
\label{eq:H_pair}
\end{equation}
Here, the total induced pair matrix is
\begin{equation}
\tilde{\Delta}_{ij}
=\sum_{\alpha=L,R}\Gamma_{ij}^{\alpha}e^{\ii(\phi_\alpha+\theta_{i\alpha}+\theta_{j\alpha})}
\tilde U_{i\alpha}\ii\sigma_y\tilde U_{j\alpha}^{T}.
\label{eq:Delta_alpha}
\end{equation}
The factor $1/2$ in Eq.~\eqref{eq:H_pair} compensates for the sum over both orderings of the two electron labels.
$\Gamma_{ij}^{\alpha}$ is the pair-tunneling rate between dots $i$ and $j$ via lead $\alpha$, with its local on-site part denoted as $\Gamma_{i\alpha} := \Gamma_{ii}^{\alpha}=\pi\rho_\alpha|t_{i\alpha}^{0}|^{2}$, where $\rho_\alpha$ is the normal-state density of states in lead $\alpha$. 
For CAR, which splits the pair between the dots, we model the interdot rate in lead $\alpha$ as
\begin{equation}
\Gamma_{12}^{\alpha}=\Gamma_{21}^{\alpha}
=\kappa_\alpha\sqrt{\Gamma_{1\alpha}\Gamma_{2\alpha}},
\qquad 0\leq\kappa_\alpha\leq1.
\label{eq:kappa_alpha}
\end{equation}
Here, $\kappa_\alpha=0$ removes CAR and $\kappa_\alpha=1$ gives the fully coherent contact result. 
Unless otherwise specified, we assume symmetric coupling to the two leads, $\Gamma_{ij}^{L}=\Gamma_{ij}^{R}:=\Gamma_{ij}$ (hence $\Gamma_{iL}=\Gamma_{iR} := \Gamma_i$) and $\kappa_L=\kappa_R := \kappa$.\footnote{This assumption does not require $\Gamma_1=\Gamma_2$; the upper/lower-arm asymmetry used in Sec.~\ref{sec:diode} is retained.} Equation~\eqref{eq:kappa_alpha} then reduces to
\begin{equation}
\Gamma_{12}=\Gamma_{21}=\kappa\sqrt{\Gamma_1\Gamma_2},
\qquad 0\leq\kappa\leq1.
\label{eq:kappa}
\end{equation}

To specify the low-energy states on which $\hat H_{\mathrm{pair}}$ acts, we denote by $(n_1,n_2)$ the charge configuration with $n_i \in \{0,1,2\}$.
For symmetric dots ($\varepsilon_i=\varepsilon$, $U_i=U$) satisfying $U>|\varepsilon|$ and $U\gtrsim 3J_{12}/4$, double occupancy is suppressed and the lowest two-electron configuration is $(1,1)$. 
The pair term connects this configuration to $(0,0)$ and $(2,2)$. Within the $(1,1)$ sector, the spin eigenstates of $\hat H_{\mathrm{dots}}$ are the singlet
\begin{subequations}\label{eq:low_energy_states}
\begin{equation}
    |S\rangle=\frac{\hat d_{1\uparrow}^{\dagger}\hat d_{2\downarrow}^{\dagger}
-\hat d_{1\downarrow}^{\dagger}\hat d_{2\uparrow}^{\dagger}}{\sqrt2}|0\rangle,
\label{eq:singlet_state}
\end{equation}
and the three triplets
\begin{align}
|T_0\rangle&=
\frac{\hat d_{1\uparrow}^{\dagger}\hat d_{2\downarrow}^{\dagger}
+\hat d_{1\downarrow}^{\dagger}\hat d_{2\uparrow}^{\dagger}}{\sqrt2}|0\rangle,
\nonumber\\
|T_+\rangle&=\hat d_{1\uparrow}^{\dagger}\hat d_{2\uparrow}^{\dagger}|0\rangle,
\qquad
|T_-\rangle=\hat d_{1\downarrow}^{\dagger}\hat d_{2\downarrow}^{\dagger}|0\rangle.
\label{eq:app_ST_states}
\end{align}
\end{subequations}
Without the pair term, the bare singlet and triplet energies are given by
\begin{equation}
E_S^{(0)}=\varepsilon_1+\varepsilon_2-\frac34 J_{12},\qquad E_T^{(0)}=\varepsilon_1+\varepsilon_2+\frac14 J_{12}.
\label{eq:bare_spin_energies}
\end{equation}
The antiferromagnetic exchange $J_{12}>0$ therefore lowers the singlet by $J_{12}$ relative to the triplets. 
If $U$ is comparable to or smaller than $3J_{12}/4$, double occupancy can become energetically competitive. 
The induced pair term hybridizes these even-parity charge and spin states and makes the ground-state spin configuration phase dependent.

\subsection{Singlet-triplet structure of CAR}
\label{subsec:car_spin}

The pair matrix in Eq.~\eqref{eq:Delta_alpha} distinguishes the two transport channels in Fig.~\ref{fig:device}(b). We first determine the spin content supplied by one lead and then combine both lead contributions. 
For local Andreev reflection ($i=j$), both electrons traverse the same link, and the invariance $\tilde U_{i\alpha}\ii\sigma_y\tilde U_{i\alpha}^T=\ii\sigma_y$ ensures purely singlet pairing for any SOC. 
CAR instead uses different links: common SOC again preserves the singlet, while relative SOC makes the pair matrix depend on their relative rotation.
For an ordered pair $i\ne j$, the SOC rotation can always be written as
\begin{dmath}
\tilde U_{i\alpha}\ii\sigma_y\tilde U_{j\alpha}^{T} = \tilde R_\alpha\ii\sigma_y ,
\end{dmath}
where $\tilde R_\alpha := \tilde U_{i\alpha}\tilde U_{j\alpha}^{\dagger} = r_{\alpha 0}\sigma_0+\ii\bm r_\alpha\cdot\bm\sigma$.
The decomposition of $\tilde R_\alpha$ into scalar and vector parts separates the singlet and triplet components. 
The real coefficients obey $r_{\alpha 0}^2+|\bm r_\alpha|^2=1$ by unitarity. 
Thus, for a split pair supplied by a single lead, the normalized singlet and triplet weights are $r_{\alpha 0}^2$ and $|\bm r_\alpha|^2$, respectively. For the planar Rashba geometry in Fig.~\ref{fig:device}(a), Appendix~\ref{appendix:derivation} gives
\begin{equation}
\begin{aligned}
r_{\alpha 0}&=\cos^2\vartheta+\sin^2\vartheta\cos(2\ggeo),\\
\bm r_\alpha&=(i-j)
\begin{pmatrix}
\sin(2\vartheta)\sin\ggeo\\
0\\
\zeta_\alpha\sin^2\vartheta\sin(2\ggeo)
\end{pmatrix},
\end{aligned}
\label{r0_rx_ry_rz}
\end{equation}
where $\zeta_L=+1$ and $\zeta_R=-1$. 
For the numerical calculations below, we set $\ggeo=\pi/4$, making the two Rashba rotation axes of each lead orthogonal. 
Equation~\eqref{r0_rx_ry_rz} then gives $r_{\alpha 0}=\cos^2\vartheta$ and hence singlet and triplet weights $\cos^4\vartheta$ and $1-\cos^4\vartheta$, respectively. 
The injected split pair thus evolves from a pure singlet at $\vartheta=0$ to a pure triplet at $\vartheta=\pi/2$.

The full junction contains coherent contributions from both leads. 
Their condensate and Peierls phases determine the total amplitude in each spin channel. 
We write the resulting nonlocal pair matrix as
\begin{equation}
\tilde\Delta_{ij}=(\psi_{ij}\sigma_0+\bm d_{ij}\cdot\bm\sigma)\ii\sigma_y,
\qquad i\neq j,
\label{eq:singlet_triplet_decomposition}
\end{equation}
with the total singlet and triplet amplitudes given by
\begin{align}
\psi_{ij}
&=\Gamma_{ij}\sum_{\alpha=L,R}
e^{\ii(\phi_\alpha+\theta_{i\alpha}+\theta_{j\alpha})}r_{\alpha 0},\nonumber\\
\bm d_{ij}
&=\ii\Gamma_{ij}\sum_{\alpha=L,R}
e^{\ii(\phi_\alpha+\theta_{i\alpha}+\theta_{j\alpha})}\bm r_\alpha.
\label{eq:singlet_triplet_amplitudes}
\end{align}
Fermionic antisymmetry requires $\tilde\Delta_{ji}=-\tilde\Delta_{ij}^{T}$, which implies $\psi_{ji}=\psi_{ij}$ and $\bm d_{ji}=-\bm d_{ij}$. 
Hence, the triplet amplitude is odd under exchange of the dot indices and vanishes for local pairing ($i=j$), whereas the singlet amplitude is even.

The action of CAR on the low-energy basis, Eq.~\eqref{eq:low_energy_states}, is characterized by $g_X=\langle X|\hat H_{\mathrm{pair}}|(0,0)\rangle$, where $X=S,T_0,T_\pm$. 
Equations~\eqref{eq:H_pair} and \eqref{eq:singlet_triplet_decomposition} give $g_S=-\sqrt2\psi_{12}$, $g_{T_0}=-\sqrt2d^z_{12}$, and $g_{T_\pm}=\pm d^x_{12}-\ii d^y_{12}$.
For equal left and right CAR rates, the two leads enter Eq.~\eqref{eq:singlet_triplet_amplitudes} with phases $e^{\pm\ii\dphi/2}$ because the Peierls phases cancel within each split pair. 
Since $r_{L0}=r_{R0}$ and $r_{Lx}=r_{Rx}$, $g_S$ and $g_{T_\pm}$ scale as $\cos(\dphi/2)$, whereas $r_{Lz}=-r_{Rz}$ gives $g_{T_0}\propto\sin(\dphi/2)$. At $\dphi=\pi$, the singlet and $T_\pm$ CAR amplitudes therefore cancel, while the $T_0$ amplitude survives provided $r_{Lz}\ne0$.
Consequently, virtual hybridization with $(0,0)$ and $(2,2)$ lowers the $T_0$-derived level but leaves the singlet and $T_\pm$ levels at their bare energies, see Fig.~\ref{fig:device}(c).
This energy gain can overcome $J_{12}$ and yield a triplet-dominated ground state, as analyzed in Sec.~\ref{sec:numerical}.

\subsection{Energy spectrum and Josephson current}
\label{subsec:energy_josephson}

We represent $\hat H_{\mathrm{eff}}$ of Eq.~\eqref{eq:Heff} in the occupation basis $\ket{n_{1\uparrow},n_{1\downarrow},n_{2\uparrow},n_{2\downarrow}}$, with $n_{i\sigma}\in\{0,1\}$. The four spin orbitals give $16$ Fock states. The dot Hamiltonian conserves the total occupation $\hat N=\sum_{i\sigma}\hat d_{i\sigma}^{\dagger}\hat d_{i\sigma}$, and the pair term connects states whose occupations differ by two. The full Hamiltonian therefore commutes with the fermion parity $\hat P=(-1)^{\hat N}$. In the occupation basis, it separates into two $8\times8$ blocks.
At each phase bias $\dphi$, exact diagonalization of the two blocks gives the many-body energies $E_{n,p}(\dphi)$ and eigenstates $\ket{n,p;\dphi}$, where $p=+(-)$ denotes even (odd) parity and $n$ is the band index.
The global ground-state energy is $E_0(\dphi)=\min_p E_{0,p}(\dphi)$.

For an individual eigenstate, we quantify its singlet and triplet content by the projection probabilities
\begin{equation}
\begin{aligned}
W_S^{(n,p)}(\dphi)
&=\left|\langle S|n,p;\dphi\rangle\right|^2,\\
W_T^{(n,p)}(\dphi)
&=\sum_m\left|\langle T_m|n,p;\dphi\rangle\right|^2.
\end{aligned}
\label{eq:weights}
\end{equation}
Their sum $P_{11}^{(n,p)}=W_S^{(n,p)}+W_T^{(n,p)}$ gives the probability that the eigenstate occupies the $(1,1)$ sector. 
For ground-state quantities below, we omit the state labels.

At finite temperature in thermodynamic equilibrium, the density matrix includes both parity sectors,
\begin{equation}
\rho(\dphi)=\frac{1}{Z(\dphi)}\sum_{n,p}
e^{-\beta E_{n,p}(\dphi)}
\ket{n,p;\dphi}\bra{n,p;\dphi},
\label{eq:density_matrix}
\end{equation}
Here $\beta=1/(k_BT)$ and $Z(\dphi)=\sum_{n,p}e^{-\beta E_{n,p}(\dphi)}$ is the partition function.
We subtract $E_0$ from all energies before normalizing the numerical Boltzmann weights.

The equilibrium Josephson current is the phase derivative of the free energy $F(\dphi)=-\beta^{-1}\ln Z(\dphi)$~\cite{droste2012josephson},
\begin{equation}
I(\dphi)=\frac{2e}{\hbar}\frac{\partial F}{\partial\dphi}
=\frac{2e}{\hbar}\Tr\left[
\rho(\dphi)\frac{\partial\hat H_{\mathrm{eff}}}{\partial\dphi}
\right].
\label{eq:app_current_ED}
\end{equation}
The trace gives the thermal average of the phase derivative of $\hat H_{\mathrm{eff}}$ in the eigenbasis. For a nondegenerate eigenstate, the Hellmann-Feynman theorem identifies its diagonal matrix element with $\partial E_{n,p}/\partial\dphi$.

Since only $\hat H_{\mathrm{pair}}$ depends on $\dphi$, in the gauge $\phi_L=+\dphi/2$ and $\phi_R=-\dphi/2$, Eq.~\eqref{eq:Delta_alpha} gives
\begin{equation}
\frac{\partial\tilde\Delta_{ij}}{\partial\dphi}
=\frac{\ii}{2}
\left(\tilde\Delta_{ij,L}-\tilde\Delta_{ij,R}\right).
\end{equation}
Substituting this derivative for the pair amplitudes in Eq.~\eqref{eq:H_pair} gives $\partial\hat H_{\mathrm{eff}}/\partial\dphi$ for use in Eq.~\eqref{eq:app_current_ED}. At zero temperature, $I=(2e/\hbar)\partial E_0/\partial\dphi$ wherever $E_0$ is differentiable.
Evaluating $I$ over a phase cycle gives the current-phase relation, with current in units of $2e\Gamma/\hbar$.

\section{Numerical Results}
\label{sec:numerical}

Throughout this section, we use $\Gamma$ as the reference energy scale. Unless otherwise specified, the dots are symmetric ($\varepsilon_i=\varepsilon$ and $U_i=U$), each dot couples equally to the two leads ($\Gamma_{iL}=\Gamma_{iR} := \Gamma_i$), and we set $\kappa_L=\kappa_R=1$, $\ggeo=\pi/4$, and $k_BT=0.005\Gamma$. We take $\Phi=0$ except in Sec.~\ref{sec:diode}. Additional parameters specific to each calculation are given in the respective subsections.

\subsection{Deep-singlet regime}
\label{subsec:deep_afm}

\begin{figure}
\includegraphics[width=\linewidth]{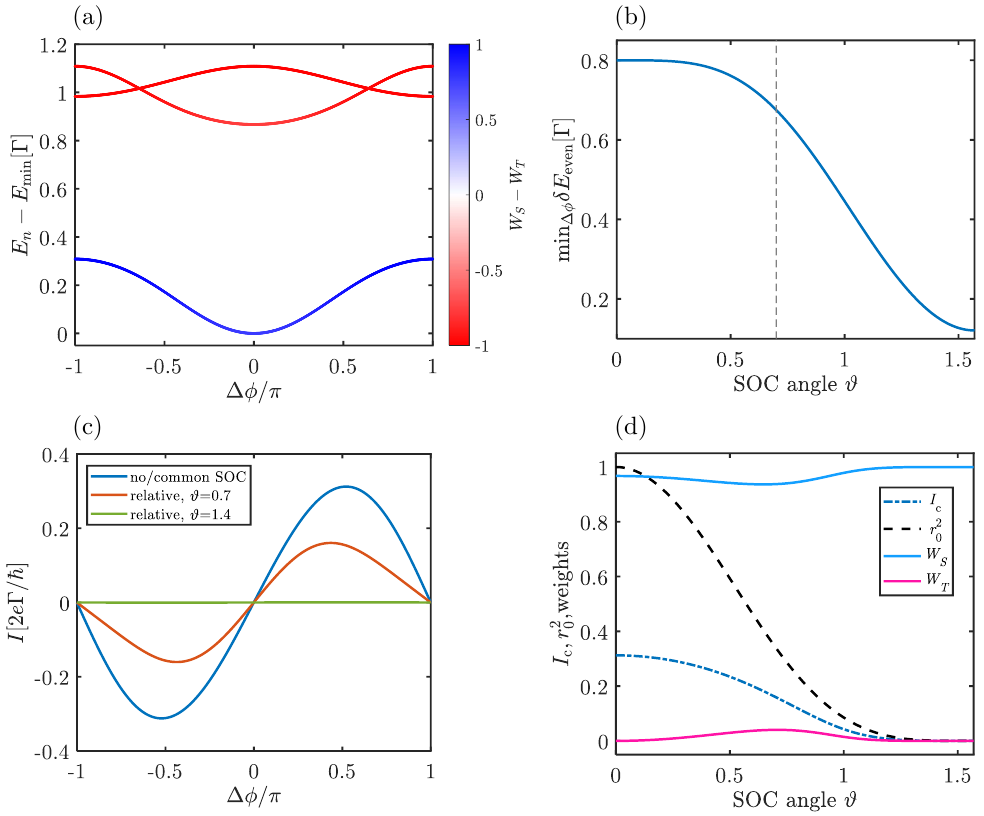}
\caption{Deep-singlet regime for the parameters specified in the text. (a) The lowest three even-parity energies versus phase, colored by $W_S^{(n,+)}-W_T^{(n,+)}$, for relative SOC. (b) The minimum gap between the two lowest even-parity branches versus SOC angle $\vartheta$; the vertical dashed line at $\vartheta = 0.7$ marks the angle used in (a). (c) Current-phase relations for no SOC, common SOC, and relative SOC at several angles. (d) Critical current $I_c$, nonlocal singlet weight $r_{\alpha 0}^2$ and singlet and triplet content at the critical current phase versus $\vartheta$.}
\label{fig:deep_afm}
\end{figure}

We firstly examine the deep-singlet regime using $\varepsilon=-4\Gamma$, $U=8\Gamma$, $J_{12}=0.8\Gamma$, $\vartheta=0.7$, and $\Gamma_i=0.6\Gamma$.
These parameters place the dots at particle-hole symmetry ($\varepsilon=-U/2$).
The charging energy and CAR coupling are chosen such that the energy lowering of the $T_0$-derived branch at $\dphi=\pi$ remains smaller than the exchange splitting $J_{12}$ throughout the SOC scan, stabilizing the singlet ground state.
As discussed in Sec.~\ref{subsec:car_spin}, without relative SOC the singlet CAR amplitude vanishes at $\dphi=\pi$, leaving an ideal $(1,1)$ singlet ground state and a triplet first excited state separated by $J_{12}$.

We characterize the spin configuration using the eigenstate-resolved weights in Eq.~\eqref{eq:weights}. 
Although both parity sectors are included in the diagonalization, Fig.~\ref{fig:deep_afm}(a) displays only the even-parity branches because the lowest odd-parity level remains above the ground state and two excited states throughout the phase cycle. 
The lowest branch and the two excited branches have $W_S^{(n,+)}-W_T^{(n,+)} \simeq \pm1$, identifying them as predominantly singlet and triplet, respectively.
Figure~\ref{fig:deep_afm}(b) tracks the minimum gap between the two lowest even-parity branches, $\min_{\Delta\phi}{\delta E_{\mathrm{even}}}$, as $\vartheta$ is varied. The gap decreases with increasing $\vartheta$ but remains finite as $\vartheta\to\pi/2$. 
The branches therefore approach without crossing, and the ground state remains singlet dominated throughout the deep-singlet regime.

In Fig.~\ref{fig:deep_afm}(c), the CPRs with common SOC and without SOC coincide because a common spin rotation preserves the singlet character of a split pair. 
Relative SOC reduces the critical current $I_c$ as $\vartheta$ increases.
Figure~\ref{fig:deep_afm}(d) shows that $I_c$ decreases along with the singlet CAR weight $r_{\alpha0}^2=\cos^4\vartheta$ of a split pair from one lead. 
Both approach zero as $\vartheta\to\pi/2$, indicating the absence of a triplet current. The ground state at the phase where $|I|$ is maximal remains singlet dominated throughout the scan. 
At $\vartheta=0$, $W_T=0$ and $W_S<1$, with $1-P_{11}=1-W_S-W_T$ accounting for the admixture of other charge configurations. As $\vartheta\to\pi/2$, $W_S\to1$ and $W_T\to0$, and the ground state approaches a pure $(1,1)$ singlet.

\subsection{Singlet-triplet crossover and branch map}
\label{subsec:crossover}

\begin{figure}
\includegraphics[width=\linewidth]{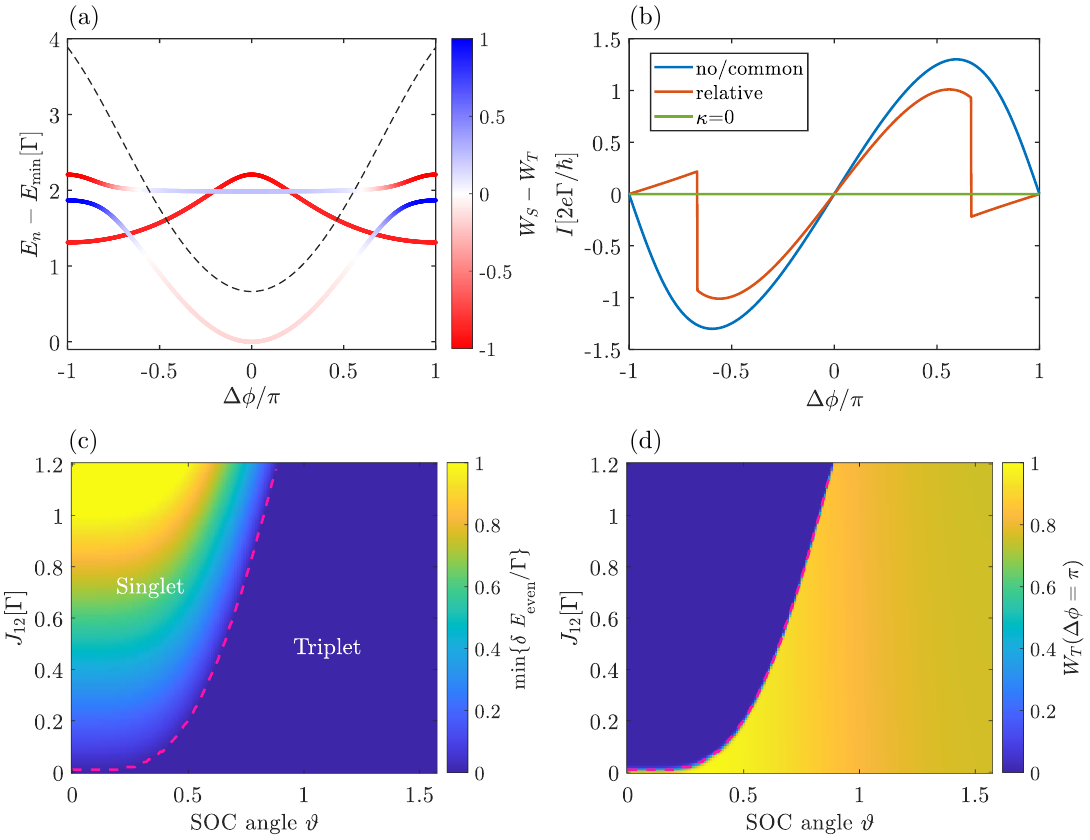}
\caption{Phase-controlled singlet-triplet crossover for the parameters specified in the text. 
(a) The lowest three even-parity energies versus phase, colored by $W_S^{(n,+)}-W_T^{(n,+)}$. 
The dashed line is the lowest odd-parity level. 
(b) Current-phase relations for relative SOC, no/common SOC, and vanishing CAR. (c) Minimum energy difference between the lowest two even-parity states, with $J_{12}$ and $\vartheta$ varied. (d) Triplet weight of the $\dphi=\pi$ ground state, with $J_{12}$ and $\vartheta$ varied. The red dashed line in (c) and (d) marks $W_T(\pi)=0.5$.}
\label{fig:crossover}
\end{figure}

We next consider a singlet-triplet crossover regime with $\varepsilon=-3\Gamma$, $U=6\Gamma$, $J_{12}=0.34\Gamma$, and $\Gamma_i=1.2\Gamma$.
The lower charging energy and stronger CAR coupling enhance the energy gain of the $T_0$-derived branch, while the smaller $J_{12}$ reduces the bare singlet-triplet splitting. 
Without relative SOC, the ground state at $\dphi=\pi$ is an ideal $(1,1)$ singlet. With relative SOC at $\vartheta=0.8$, the energy gain at $\dphi=\pi$ exceeds $J_{12}$. The two lowest even-parity branches cross exactly in the phase sweep as shown in Fig.~\ref{fig:crossover}(a), and the ground state becomes triplet dominated toward $\dphi=\pi$. 
The lowest odd-parity level remains above the ground state throughout the phase cycle, so the ground state is even and can still contain substantial charge admixture.

The branch crossing produces a sharp change of slope in the CPR, as shown in Fig.~\ref{fig:crossover}(b), in contrast to the smooth current suppression in the deep-singlet regime. 
Removing CAR by setting $\kappa=0$ eliminates the supercurrent, showing that coherent Cooper-pair splitting is essential for both the singlet transport channel and the singlet-triplet crossover.

Figure~\ref{fig:crossover}(c) shows the minimum gap between the two lowest even-parity branches over a phase cycle for each $(J_{12},\vartheta)$. 
The gap closes at a larger $\vartheta$ as $J_{12}$ increases, because stronger triplet CAR is needed to overcome the exchange splitting. 
The red dashed line traces the crossover boundary, using $W_T(\pi)=0.5$ as the criterion. 
Above this SOC threshold, the two branches cross during the phase sweep.
Figure~\ref{fig:crossover}(d) shows the ground-state triplet weight at fixed phase $\dphi=\pi$. 
For a given $J_{12}$, the ground state is singlet dominated on the small-angle side of this line and triplet dominated on the large-angle side. 
Finite temperature rounds the crossing, with higher temperatures producing a smoother transition.

\subsection{Spin-configuration selection and Josephson diode response}
\label{sec:diode}

The Josephson diode effect requires the simultaneous breaking of spatial inversion and time-reversal symmetry. A singlet-triplet crossover alone is therefore insufficient to generate nonreciprocity: if the system retains a symmetry enforcing $I(\dphi)=-I(-\dphi)$, the forward and reverse critical currents remain equal even when the ground state switches from a singlet-derived to a triplet-derived branch. 
To realize the Josephson diode effect in the present SQUID, we introduce an upper/lower arm asymmetry to break spatial inversion symmetry and turn on the magnetic flux to break time-reversal symmetry. 
We then quantify diode response by forward and reverse critical currents, $I_c^+=\max_{\dphi}I(\dphi)$, $I_c^-=-\min_{\dphi}I(\dphi)$, and diode efficiency, $\eta=(I_c^+-I_c^-)/(I_c^++I_c^-)$.

Once both symmetries are broken, the phase-dependent spin configuration can amplify the diode effect. 
We will see that the efficiency is largest when $I_c^+$ and $I_c^-$ sample markedly different spin configurations of the adiabatic ground state. 
The current matrix elements and local CPR curvatures at the two extrema then differ, allowing a larger asymmetry than on a weakly varying spin background. 
We refer to this as \emph{spin-configuration selection}, which is an intrabranch variant of the branch-selection mechanism proposed in Ref.~\cite{zhang2026many}.
It does not require a crossing between distinct even-parity eigenbranches and should be regarded as the intrabranch realization of the even-parity branch-selection mechanism: the eigenbranch label remains fixed, while the selected many-body spin configuration changes with phase.

\begin{figure}
\includegraphics[width=\linewidth]{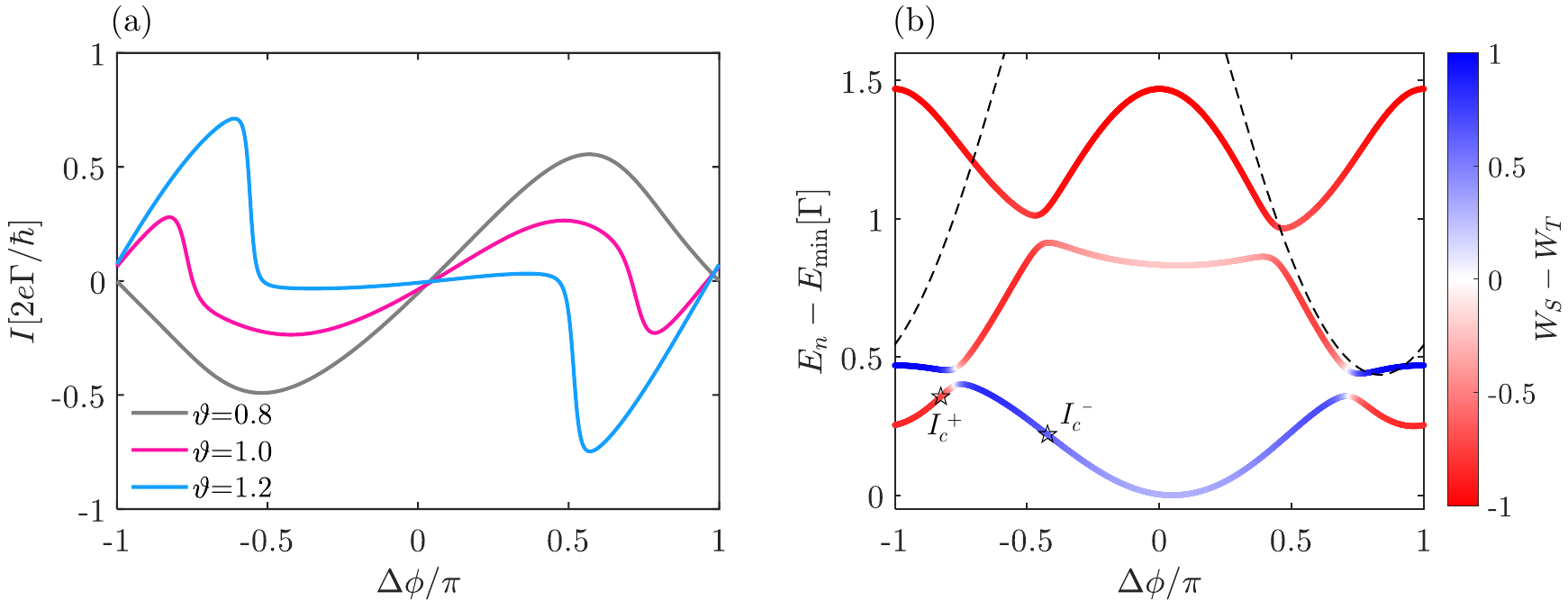}
\caption{Josephson diode effect in the SQUID for the parameters specified in the text. (a) Nonreciprocal CPRs with upper/lower-arm asymmetry and magnetic flux at several SOC angles. (b) The lowest three even-parity energies versus phase, colored by $W_S^{(n,+)}-W_T^{(n,+)}$, for the most nonreciprocal curve. The pentagrams mark the forward and reverse critical currents. The dashed line is the lowest odd-parity level.}
\label{fig:diode}
\end{figure}

We now quantify this mechanism using $\Gamma_1=1.8\Gamma$, $\Gamma_2=0.6\Gamma$, $\Phi=-0.8\Phi_0$, $J_{12}=1.0\Gamma$, $\varepsilon=-3\Gamma$, and $U=7\Gamma$.
Figure~\ref{fig:diode}(a) shows the CPRs for $\vartheta=0.8$, $1.0$, and $1.2$. 
The $\vartheta=1.0$ curve is the most nonreciprocal, with $I_c^+=0.279$, $I_c^-=0.235$, and $|\eta|=0.085$. 
The two lowest even-parity eigenbranches remain separated by at least $0.0616\Gamma$, so both current extrema lie on the same adiabatic ground-state branch. 
Their spin configurations nevertheless differ markedly, as indicated by the color coding in Fig.~\ref{fig:diode}(b): the pentagram marking $I_c^+$ lies on the triplet-dominated part of the branch, with $W_T\simeq0.80$, whereas the pentagram marking $I_c^-$ lies on the singlet-dominated part, with $W_S\simeq0.78$. 
The enhanced asymmetry therefore correlates with phase-dependent spin configuration, not with switching between distinct eigenbranches; the selected object is the spin configuration along a single branch.

\begin{figure}
\includegraphics[width=\linewidth]{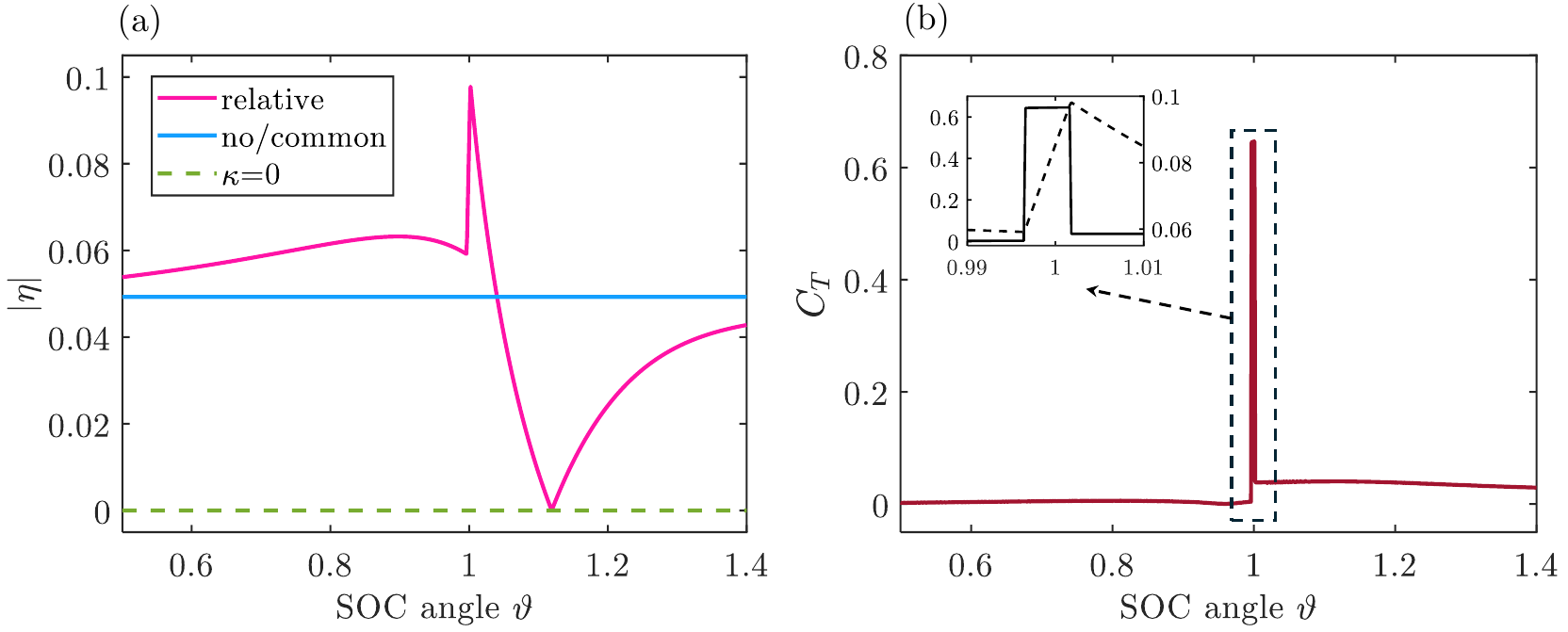}
\caption{Spin-configuration branch selection in the Josephson diode response for the parameters specified in the text. (a) Absolute diode efficiency $|\eta|$ versus SOC angle for relative SOC, no/common SOC, and vanishing CAR ($\kappa = 0$). (b) Spin-configuration contrast $C_T=|W_T(\dphi_+)-W_T(\dphi_-)|$ versus $\vartheta$; Inset: $C_T$ (solid line) and $|\eta|$ (dashed line) in the vicinity of $\vartheta=1$. }
\label{fig:diode_enhanced}
\end{figure}

Figure~\ref{fig:diode_enhanced}(a) shows the absolute diode efficiency $|\eta|$ as a function of the SOC angle $\vartheta$. With relative SOC, $|\eta|$ exhibits a sharp peak near $\vartheta=1$. 
The no-SOC and common-SOC curves coincide at $|\eta|\simeq0.049$, the baseline set by arm asymmetry and magnetic flux. 
For $\kappa=0$, the supercurrent vanishes in this parameter regime and $\eta$ is undefined.
Figure~\ref{fig:diode_enhanced}(b) shows how the ground-state triplet content differs between the forward and reverse critical-current phases, which is quantified by
\begin{equation}
C_T=\left|W_T(\dphi_+)-W_T(\dphi_-)\right|,
\end{equation}
where $\dphi_+$ and $\dphi_-$ are the phases at which the current reaches $I_c^+$ and $-I_c^-$, respectively. 
The contrast $C_T$ is small away from $\vartheta\simeq1$ and peaks sharply at about $0.64$ near the maximum of $|\eta|$ in panel (a), confirming the spin-configuration selection mechanism: sampling markedly different spin configurations between the forward and reverse critical-current phases along the same gapped ground-state branch induces an enhanced diode efficiency.

\begin{figure}
\includegraphics[width=\linewidth]{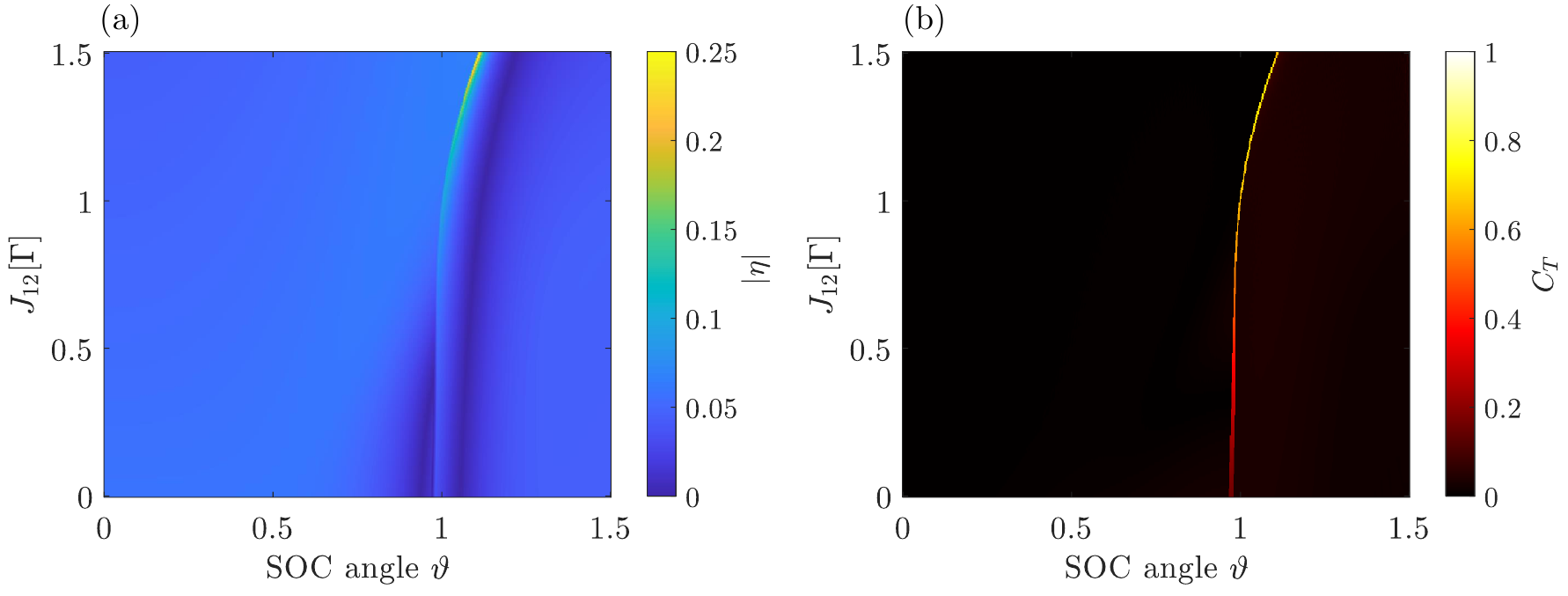}
\caption{Diode-efficiency map and spin-configuration contrast for the remaining parameters specified in the text, with $J_{12}$ and $\vartheta$ varied. (a) Absolute diode efficiency $|\eta|$. (b) Contrast $C_T=|W_T(\dphi_+)-W_T(\dphi_-)|$ over the same window.}
\label{fig:diode_map}
\end{figure}

Figure~\ref{fig:diode_map}(a) maps the absolute diode efficiency $|\eta|$ in the $(J_{12},\vartheta)$ plane, with the other parameters fixed to those of Fig.~\ref{fig:diode}. The efficiency is enhanced in a narrow band near $\vartheta=1$, and the enhancement is most pronounced at larger $J_{12}$.
Figure~\ref{fig:diode_map}(b) shows the triplet-weight contrast $C_T$ between the two critical-current phases over the same parameter range. 
The region of large $C_T$ overlaps with the band of enhanced diode efficiency in panel (a), supporting the intrabranch selection mechanism, in which the forward and reverse critical currents probe markedly different spin configurations along the same ground-state branch.

\section{Conclusions}
\label{sec:conclusions}

We have shown that relative Rashba SOC in an antiferromagnetically coupled DQD SQUID controls the spin state of a nonlocally split Cooper pair.
Unequal spin rotations on the two arms generate a triplet CAR component, so that the pair carries both singlet and triplet weight while local Andreev reflection remains purely singlet.
In the deep-singlet regime, this spin selectivity suppresses the critical current while the ground state stays singlet dominated.
At $\dphi=\pi$ the singlet and $T_\pm$ CAR amplitudes cancel. Once the energy gain of the surviving $T_0$ channel exceeds $J_{12}$, the $T_0$-derived branch becomes the ground state, the two lowest even-parity branches cross, and the CPR develops a sharp feature, realizing a singlet-triplet crossover entirely within the even-parity sector.

Our central result is \emph{spin-configuration selection}: with unequal SQUID arms and a magnetic flux, the forward and reverse critical currents sample distinct triplet- and singlet-dominated spin configurations along a single gapped adiabatic branch, with the diode efficiency enhancing where the triplet-weight contrast $C_T$ between the two critical-current phases is largest.
This intrabranch mechanism complements the parity-branch selection of our previous work Ref.~\cite{zhang2026many}, establishing many-body state selection, whether by branch or by spin configuration, as a general route to Josephson diode enhancement.

\begin{acknowledgments}
J. Y. acknowledges the National Natural Science Foundation of China (Grant No. 12504288) and the Science and Technology Commission of Shanghai Municipality (Grant No. 25ZR1402550).
\end{acknowledgments}

\appendix

\section{Derivation of the effective Hamiltonian}
\label{appendix:selfenergy}

We derive Eq.~\eqref{eq:Heff} by integrating out the superconducting leads in the wide-band limit (WBL) and then taking the superconducting atomic limit.

We use the following Nambu spinors for the dots and leads,
\begin{align*}
\check\Psi_i
&=(\hat d_{i\uparrow},\hat d_{i\downarrow},
\hat d_{i\uparrow}^{\dagger},\hat d_{i\downarrow}^{\dagger})^T,\\
\check\Psi_{\alpha k}&=
(\hat c_{\alpha k\uparrow},\hat c_{\alpha k\downarrow},
\hat c_{\alpha,-k\uparrow}^{\dagger},
\hat c_{\alpha,-k\downarrow}^{\dagger})^T,
\end{align*}
where a check denotes Nambu $\otimes$ spin space.

\emph{Leads in the Nambu space.}
Up to a constant, Eq.~\eqref{eq:H_leads} then reads $\hat H_{\mathrm{leads}}=\frac12\sum_{\alpha k}\check\Psi_{\alpha k}^{\dagger}\check h_{\alpha k}\check\Psi_{\alpha k}$, with the Bogoliubov-de Gennes kernel
\begin{equation}
    \check h_{\alpha k}=
    \begin{pmatrix}
        \xi_{\alpha k}\sigma_0 & -\Delta_{\mathrm{sc}}e^{\ii\phi_\alpha}\ii\sigma_y\\
        \Delta_{\mathrm{sc}}e^{-\ii\phi_\alpha}\ii\sigma_y & -\xi_{\alpha k}\sigma_0
    \end{pmatrix},
    \label{eq:app_h_nambu}
\end{equation}
where each block is a $2\times2$ spin matrix. The bare retarded Green function of lead $\alpha$ follows as
\begin{equation}
\begin{aligned}
    \check g_{\alpha k}^{r}(\omega)
    &=\left[(\omega+\ii0^+)-\check h_{\alpha k}\right]^{-1}
    =\frac{1}{D_{\alpha k}(\omega)}\\
    &\quad\times
    \begin{pmatrix}
        (\omega+\ii0^++\xi_{\alpha k})\sigma_0 & -\Delta_{\mathrm{sc}}e^{\ii\phi_\alpha}\ii\sigma_y\\
        \Delta_{\mathrm{sc}}e^{-\ii\phi_\alpha}\ii\sigma_y & (\omega+\ii0^+-\xi_{\alpha k})\sigma_0
    \end{pmatrix},
\end{aligned}
    \label{eq:app_g_nambu}
\end{equation}
with $D_{\alpha k}(\omega)=(\omega+\ii0^+)^2-\xi_{\alpha k}^2-|\Delta_{\mathrm{sc}}|^2$. The diagonal blocks describe normal propagation, while the off-diagonal blocks encode anomalous pairing correlations; in particular, the anomalous propagator is the upper-right block,
\begin{equation}
    \tilde g_{\alpha k}^{12,r}(\omega)=
    -\frac{\Delta_{\mathrm{sc}}e^{\ii\phi_\alpha}\ii\sigma_y}
    {D_{\alpha k}(\omega)}.
    \label{eq:app_lead_anom_g}
\end{equation}
Its proportionality to $\ii\sigma_y$ reflects the spin-singlet pairing of the parent superconductor.

\emph{Tunneling in the Nambu space.} In the same basis, Eq.~\eqref{eq:H_T} takes the form
\[
\hat H_{\mathrm{hyb}}
=\frac12\sum_{i\alpha,k}
\left[\check\Psi_i^{\dagger}\check{\mathcal T}_{i\alpha}
\check\Psi_{\alpha k}+\mathrm{H.c.}\right],
\]
with the Nambu tunneling kernel
\begin{equation}
    \check{\mathcal T}_{i\alpha}=
    \begin{pmatrix}
        -\tilde t_{i\alpha} & 0 \\
        0 & \tilde t_{i\alpha}^{*}
    \end{pmatrix}.
    \label{eq:T_nambu}
\end{equation}
The factor $1/2$ accounts for Nambu doubling, and the hole block is the negative complex conjugate of the electron block.

\emph{Lead self-energy.} The Dyson equation for the retarded dot Green's function reads
\[
\check G^{-1}(\omega)=\check G_0^{-1}(\omega)
-\check\Sigma^{\mathrm{leads}}(\omega)
-\check\Sigma^{\mathrm{int}}(\omega).
\]
The inverse acts on dot, Nambu, and spin indices. Here $\check G_0$ is the Green's function of the isolated, noninteracting dots, $\check\Sigma^{\mathrm{int}}$ accounts for the dot interactions, and $\check\Sigma^{\mathrm{leads}}=\sum_\alpha\check\Sigma^\alpha$ is the lead contribution. For each dot pair, the Green's function and the self-energy share the Nambu block structure
\[
\check G_{ij}(\omega)=
\begin{pmatrix}
\tilde G^{11}_{ij}(\omega) & \tilde G^{12}_{ij}(\omega)\\
\tilde G^{21}_{ij}(\omega) & \tilde G^{22}_{ij}(\omega)
\end{pmatrix}.
\]
The diagonal blocks describe normal propagation and the off-diagonal blocks describe anomalous propagation. Integrating out the quadratic degrees of freedom of lead $\alpha$ gives the exact lead contribution
\begin{equation}
    \check\Sigma_{ij}^{\alpha}(\omega)
    =\sum_k\check{\mathcal T}_{i\alpha}\check g_{\alpha k}^{r}(\omega)\check{\mathcal T}_{j\alpha}^{\dagger},
    \label{eq:app_selfenergy}
\end{equation}
a $4\times4$ Nambu matrix whose anomalous block reads
\begin{equation}
    \tilde\Sigma_{ij}^{12,\alpha}(\omega)
    =-\sum_k \tilde t_{i\alpha}\tilde g_{\alpha k}^{12,r}(\omega)\tilde t_{j\alpha}^{T}.
    \label{eq:app_sigma12}
\end{equation}
In the WBL~\cite{bruus2004many}, the leads are treated as featureless reservoirs with a constant normal-state density of states $\rho_\alpha$, so that $\sum_k\to\rho_\alpha\int d\xi$. Inserting Eq.~\eqref{eq:app_lead_anom_g} then gives
\begin{equation}
\begin{aligned}
    \tilde\Sigma_{ij}^{12,\alpha}(\omega)
    &=\rho_\alpha\Delta_{\mathrm{sc}}e^{\ii\phi_\alpha} \tilde t_{i\alpha}\ii\sigma_y\tilde t_{j\alpha}^{T}\\
    &\quad\times\int_{-\infty}^{\infty}\frac{d\xi}{(\omega+\ii0^+)^2-\xi^2-|\Delta_{\mathrm{sc}}|^2}.
\end{aligned}
    \label{eq:app_sigma_wbl}
\end{equation}
For subgap frequencies, $|\omega|<\Delta_{\mathrm{sc}}$, the remaining integral is
\[
\int_{-\infty}^{\infty}\frac{d\xi}{D_{\alpha k}(\omega)}
=-\frac{\pi}{\sqrt{\Delta_{\mathrm{sc}}^2-(\omega+\ii0^+)^2}}.
\]

\emph{Superconducting atomic limit.} We take $\Delta_{\mathrm{sc}}\to\infty$ at fixed $\omega$, dot parameters, and tunnel couplings~\cite{review1,vzonda2023generalized}. The threshold for real lead quasiparticle excitations diverges, while virtual tunneling still mediates Cooper-pair transfer. In the normal blocks, the terms odd in $\xi$ integrate to zero and the remaining terms vanish as $\omega/\Delta_{\mathrm{sc}}$. For the anomalous block, we use
\[
\lim_{\Delta_{\mathrm{sc}}\to\infty}
\frac{\Delta_{\mathrm{sc}}}{\sqrt{\Delta_{\mathrm{sc}}^2-(\omega+\ii0^+)^2}}=1.
\]
Equation~\eqref{eq:app_sigma_wbl} then gives the frequency-independent anomalous self-energy
\begin{equation}
    \tilde\Sigma_{ij}^{12,\alpha}(\omega)
    =-\pi\rho_\alpha e^{\ii\phi_\alpha} \tilde t_{i\alpha}\ii\sigma_y\tilde t_{j\alpha}^{T}.
    \label{eq:app_sigma0}
\end{equation}
The lower-left block is the Hermitian conjugate of the upper-right block in the full dot and spin space. The static lead self-energy therefore contributes the quadratic operator
\[
\hat H_{\mathrm{pair}}=
\frac12\sum_{ij}\check\Psi_i^\dagger
\check\Sigma^{\mathrm{leads}}_{ij}(\omega)\check\Psi_j .
\]
Expanding this expression in dot creation and annihilation operators gives Eq.~\eqref{eq:H_pair}, with $\tilde\Delta_{ij,\alpha}=-\tilde\Sigma_{ij}^{12,\alpha}(\omega)$. Substituting the tunneling matrices into Eq.~\eqref{eq:app_sigma0} gives the pair amplitude in Eq.~\eqref{eq:Delta_alpha}, with $\Gamma_{ij}^{\alpha}=\pi\rho_\alpha t^0_{i\alpha}t^0_{j\alpha}$ for fully coherent contacts. Equation~\eqref{eq:kappa} incorporates reduced CAR phenomenologically. Adding $\hat H_{\mathrm{pair}}$ to $\hat H_{\mathrm{dots}}$ yields Eq.~\eqref{eq:Heff}, with the dot interactions retained explicitly.

\section{Derivation of singlet and triplet CAR weight}
\label{appendix:derivation}
We now derive Eq.~\eqref{r0_rx_ry_rz}. We begin with the invariance of the singlet tensor under an $SU(2)$ rotation,
\begin{equation}
\tilde U\ii\sigma_y\tilde U^{T}=\ii\sigma_y .
\label{eq:app_singlet_invariance}
\end{equation}
Multiplying this identity by $\tilde U^{\dagger}$ from the left gives
\begin{equation}
\ii\sigma_y\tilde U^{T}=\tilde U^{\dagger}\ii\sigma_y .
\label{eq:app_move_transpose}
\end{equation}
Therefore a split pair injected from lead $\alpha$ has spin matrix
\begin{align}
\tilde B_\alpha
&=\tilde U_{i\alpha}\ii\sigma_y\tilde U_{j\alpha}^{T}\nonumber\\
&=\tilde U_{i\alpha}\tilde U_{j\alpha}^{\dagger}\ii\sigma_y
\equiv \tilde R_\alpha\ii\sigma_y ,
\label{eq:app_R_derivation}
\end{align}
where $i\neq j$. The relative product $\tilde R_\alpha=\tilde U_{i\alpha}\tilde U_{j\alpha}^{\dagger}$ is the spin rotation seen by the
two electrons relative to each other. Every $SU(2)$ matrix can be written as
\begin{equation}
\tilde R_\alpha=r_{\alpha 0}\sigma_0+\ii\bm r_\alpha\cdot\bm\sigma ,
\label{eq:app_quaternion_derivation}
\end{equation}
with real $r_{\alpha 0}$ and $\bm r_\alpha$.
Comparing $\tilde B_\alpha=(r_{\alpha 0}\sigma_0+\ii\bm r_\alpha\cdot\bm\sigma)\ii\sigma_y$ with the singlet-triplet decomposition
$(\psi_{ij}\sigma_0+\bm d_{ij}\cdot\bm\sigma)\ii\sigma_y$, the singlet amplitude is proportional to $r_{\alpha 0}$ and the triplet vector is proportional to $\ii\bm r_\alpha$. 
The factor of $\ii$ affects the phase, not the weight, so the singlet and triplet CAR weights of lead $\alpha$ are $r_{\alpha 0}^2$ and $|\bm r_\alpha|^2$, respectively. 
Unitarity gives
\begin{equation}
\tilde R_\alpha \tilde R_\alpha^\dagger
=\left(r_{\alpha 0}^2+|\bm r_\alpha|^2\right)\sigma_0
=\sigma_0 ,
\label{eq:app_quaternion_norm}
\end{equation}
therefore
\begin{equation}
r_{\alpha 0}^2+|\bm r_\alpha|^2=1.
\end{equation}

For the planar Rashba geometry, take the two links connected to a given lead to have the same SOC angle $\vartheta$ but different unit axes
$\bm n_{i\alpha}$ and $\bm n_{j\alpha}$:
\begin{equation}
\tilde U_{i\alpha}=c\sigma_0+\ii s \bm n_{i\alpha}\cdot\bm\sigma,
\qquad
c=\cos\vartheta,\quad s=\sin\vartheta .
\label{eq:app_U_equal_angle}
\end{equation}
Then
\begin{align}
\tilde R_\alpha&=
\left(c\sigma_0+\ii s \bm n_{i\alpha}\cdot\bm\sigma\right)
\left(c\sigma_0-\ii s \bm n_{j\alpha}\cdot\bm\sigma\right)
\nonumber\\
&=\left(c^2+s^2\bm n_{i\alpha}\cdot\bm n_{j\alpha}\right)\sigma_0
\nonumber\\
&\quad+\ii\left[
cs(\bm n_{i\alpha}-\bm n_{j\alpha})
+s^2(\bm n_{i\alpha}\times\bm n_{j\alpha})
\right]\cdot\bm\sigma ,
\label{eq:app_R_equal_angle}
\end{align}
where we used
$(\bm a\cdot\bm\sigma)(\bm b\cdot\bm\sigma)
=(\bm a\cdot\bm b)\sigma_0+\ii(\bm a\times\bm b)\cdot\bm\sigma$.
Thus
\begin{align}
r_{\alpha 0}&=c^2+s^2\bm n_{i\alpha}\cdot\bm n_{j\alpha},
\nonumber\\
\bm r_\alpha&=
cs(\bm n_{i\alpha}-\bm n_{j\alpha})
+s^2(\bm n_{i\alpha}\times\bm n_{j\alpha}).
\label{eq:app_r0_r}
\end{align}

In the symmetric planar device, the two Rashba axes attached to one lead have
\begin{align}
\bm n_{i\alpha}\cdot\bm n_{j\alpha}&=\cos(2\ggeo),\nonumber\\
\bm n_{i\alpha}\times\bm n_{j\alpha}&=(i-j)\zeta_{\alpha}\sin(2\ggeo)\hat{\bm z},\nonumber\\
\bm n_{i\alpha}-\bm n_{j\alpha}&=2(i-j)\sin(\ggeo)\hat{\bm x},
\label{eq:app_axis_geometry}
\end{align}
where $\zeta_L=+1,\zeta_R=-1$. 
Substituting Eq.~\eqref{eq:app_axis_geometry} into Eq.~\eqref{eq:app_r0_r}, one obtains Eq.~\eqref{r0_rx_ry_rz} in the main text.

\bibliography{refs}

@article{Zonda:2015aa,
	author = {{\v Z}onda, M. and Pokorn{\'y}, V. and Jani{\v s}, V. and Novotn{\'y}, T.},
	date = {2015/03/06},
	doi = {10.1038/srep08821},
	id = {{\v Z}onda2015},
	isbn = {2045-2322},
	journal = {Scientific Reports},
	number = {1},
	pages = {8821},
	title = {{Perturbation theory of a superconducting $0$-$\pi$ impurity quantum phase transition}},
	url = {https://doi.org/10.1038/srep08821},
	volume = {5},
	year = {2015}}

@article{review1,
	author = {Meden, Volker},
	issue = {16},
	journal = {J. Phys.: Condens. Matter},
	pages = {163001},
	title = {The {Anderson--Josephson} quantum dot---a theory perspective},
	volume = {31},
	year = {2019},
	doi = {10.1088/1361-648x/aafd6a}}

@article{defranceschi2010hybrid,
	author = {De Franceschi, Silvano and Kouwenhoven, Leo and Sch{\"o}nenberger, Christian and Wernsdorfer, Wolfgang},
	journal = {Nat. Nanotechnol.},
	number = {10},
	pages = {703--711},
	publisher = {Nature Publishing Group},
	title = {Hybrid superconductor--quantum dot devices},
	volume = {5},
	year = {2010},
	doi = {10.1038/nnano.2010.173}}

@article{deacon2015cooper,
	author = {Deacon, RS and Oiwa, A and Sailer, J and Baba, S and Kanai, Y and Shibata, K and Hirakawa, K and Tarucha, S},
	journal = {Nat. Commun.},
	number = {1},
	pages = {7446},
	publisher = {Nature Publishing Group UK London},
	title = {{Cooper pair splitting in parallel quantum dot Josephson junctions}},
	volume = {6},
	year = {2015},
	doi = {10.1038/ncomms8446}}

@article{kadlecova2019practical,
	author = {Kadlecov{\'a}, Al{\v{z}}b{\v{e}}ta and {\v{Z}}onda, Martin and Pokorn{\`y}, Vladislav and Novotn{\`y}, Tom{\'a}{\v{s}}},
	journal = {Phys. Rev. Appl.},
	number = {4},
	pages = {044094},
	publisher = {APS},
	title = {{Practical guide to quantum phase transitions in quantum-dot-based tunable Josephson junctions}},
	volume = {11},
	year = {2019},
	doi = {10.1103/PhysRevApplied.11.044094}}

@article{bargerbos2022singlet,
	author = {Bargerbos, Arno and Pita-Vidal, Marta and {\v{Z}}itko, Rok and {\'A}vila, Jes{\'u}s and Splitthoff, Lukas J and Gr{\"u}nhaupt, Lukas and Wesdorp, Jaap J and Andersen, Christian K and Liu, Yu and Kouwenhoven, Leo P and others},
	journal = {PRX Quantum},
	number = {3},
	pages = {030311},
	publisher = {APS},
	title = {Singlet-doublet transitions of a quantum dot {Josephson} junction detected in a transmon circuit},
	volume = {3},
	year = {2022},
	doi = {10.1103/PRXQuantum.3.030311}}

@article{martin2011josephson,
	author = {Mart{\'\i}n-Rodero, A and Levy Yeyati, A},
	journal = {Adv. Phys.},
	number = {6},
	pages = {899--958},
	publisher = {Taylor \& Francis},
	title = {{Josephson and Andreev} transport through quantum dots},
	volume = {60},
	year = {2011},
	doi = {10.1080/00018732.2011.624266}}

@article{doh2005tunable,
	author = {Doh, Yong-Joo and van Dam, Jorden A. and Roest, Aarnoud L. and Bakkers, Erik P. A. M. and Kouwenhoven, Leo P. and De Franceschi, Silvano},
	journal = {Science},
	number = {5732},
	pages = {272--275},
	title = {Tunable Supercurrent Through Semiconductor Nanowires},
	volume = {309},
	year = {2005},
	doi = {10.1126/science.1113523}}

@article{jorgensen2007critical,
	author = {J{\o}rgensen, H. I. and Novotn{\'y}, T. and Grove-Rasmussen, K. and Flensberg, K. and Lindelof, P. E.},
	doi = {10.1021/nl071152w},
	journal = {Nano Lett.},
	number = {8},
	pages = {2441--2445},
	publisher = {ACS},
	title = {Critical current $0$-$\pi$ transition in designed {Josephson} quantum dot junctions},
	volume = {7},
	year = {2007}}

@article{vandam2006supercurrent,
	author = {van Dam, Jorden A. and Nazarov, Yuli V. and Bakkers, Erik P. A. M. and De Franceschi, Silvano and Kouwenhoven, Leo P.},
	journal = {Nature},
	number = {7103},
	pages = {667--670},
	title = {Supercurrent reversal in quantum dots},
	volume = {442},
	year = {2006},
	doi = {10.1038/nature05018}}

@article{eichler2007evenodd,
	author = {Eichler, A. and Weiss, M. and Oberholzer, S. and Sch{\"o}nenberger, C. and Levy Yeyati, A. and Cuevas, J. C. and Mart{\'\i}n-Rodero, A.},
	journal = {Phys. Rev. Lett.},
	number = {12},
	pages = {126602},
	publisher = {APS},
	title = {Even-Odd Effect in {Andreev} Transport through a Carbon Nanotube Quantum Dot},
	volume = {99},
	year = {2007},
	doi = {10.1103/PhysRevLett.99.126602}}

@article{debbarma2023josephson,
	author = {Debbarma, Rousan and Tsintzis, Athanasios and Aspegren, Markus and Souto, Rub{\'e}n Seoane and Lehmann, Sebastian and Dick, Kimberly and Leijnse, Martin and Thelander, Claes},
	journal = {Phys. Rev. Lett.},
	number = {25},
	pages = {256001},
	publisher = {APS},
	title = {Josephson junction $\pi$-$0$ transition induced by orbital hybridization in a double quantum dot},
	volume = {131},
	year = {2023},
	doi = {10.1103/PhysRevLett.131.256001}}

@article{siano2004josephson,
	author = {Siano, F and Egger, R},
	journal = {Phys. Rev. Lett.},
	number = {4},
	pages = {047002},
	publisher = {APS},
	title = {Josephson current through a nanoscale magnetic quantum dot},
	volume = {93},
	year = {2004},
	doi = {10.1103/PhysRevLett.93.047002}}

@article{cheng2023josephson,
	author = {Cheng, Qiang and Sun, Qing-Feng},
	journal = {Phys. Rev. B},
	number = {18},
	pages = {184511},
	publisher = {APS},
	title = {Josephson diode based on conventional superconductors and a chiral quantum dot},
	volume = {107},
	year = {2023},
	doi = {10.1103/PhysRevB.107.184511}}

@article{probst2016signatures,
	author = {Probst, B and Dom{\'\i}nguez, F and Schroer, A and Yeyati, A Levy and Recher, P},
	journal = {Phys. Rev. B},
	number = {15},
	pages = {155445},
	publisher = {APS},
	title = {{Signatures of nonlocal Cooper-pair transport and of a singlet-triplet transition in the critical current of a double-quantum-dot Josephson junction}},
	volume = {94},
	year = {2016},
	doi = {10.1103/PhysRevB.94.155445}}

@article{debbarma2022josephson,
	author = {Debbarma, Rousan and Aspegren, Markus and Bostr{\"o}m, Florinda Vi{\~n}as and Lehmann, Sebastian and Dick, Kimberly and Thelander, Claes},
	journal = {Phys. Rev. B},
	number = {18},
	pages = {L180507},
	publisher = {APS},
	title = {Josephson current via spin and orbital states of a tunable double quantum dot},
	volume = {106},
	year = {2022},
	doi = {10.1103/PhysRevB.106.L180507}}

@article{luitz2012understanding,
	author = {Luitz, David J and Assaad, Fakher F and Novotn{\`y}, Tom{\'a}{\v{s}} and Karrasch, Christoph and Meden, Volker},
	journal = {Phys. Rev. Lett.},
	number = {22},
	pages = {227001},
	publisher = {APS},
	title = {{Understanding the Josephson current through a Kondo-correlated quantum dot}},
	volume = {108},
	year = {2012},
	doi = {10.1103/PhysRevLett.108.227001}}

@article{buitelaar2002quantum,
	author = {Buitelaar, M. R. and Nussbaumer, T. and Sch{\"o}nenberger, C.},
	doi = {10.1103/PhysRevLett.89.256801},
	journal = {Phys. Rev. Lett.},
	number = {25},
	pages = {256801},
	title = {Quantum Dot in the {Kondo} Regime Coupled to Superconductors},
	volume = {89},
	year = {2002}}

@article{maurand2012firstorder,
	author = {Maurand, Romain and Meng, Tobias and Bonet, Edgar and Florens, Serge and Marty, La{\"e}titia and Wernsdorfer, Wolfgang},
	doi = {10.1103/PhysRevX.2.011009},
	journal = {Phys. Rev. X},
	number = {1},
	pages = {011009},
	title = {{First-order $0$-$\pi$ quantum phase transition in the {Kondo} regime of a superconducting carbon-nanotube quantum dot}},
	volume = {2},
	year = {2012}}

@article{PhysRevB.102.220505,
	author = {Bouman, Dani\"el and van Gulik, Ruben J. J. and Steffensen, Gorm and Pataki, D\'avid and Boross, P\'eter and Krogstrup, Peter and Nyg\aa{}rd, Jesper and Paaske, Jens and P\'alyi, Andr\'as and Geresdi, Attila},
	issue = {22},
	journal = {Phys. Rev. B},
	month = {Dec},
	numpages = {6},
	pages = {220505(R)},
	publisher = {American Physical Society},
	title = {{Triplet-blockaded Josephson supercurrent in double quantum dots}},
	volume = {102},
	year = {2020},
	doi = {10.1103/PhysRevB.102.220505}}

@article{estrada2018supercurrent,
	author = {Estrada Salda{\~n}a, JC and Vekris, A and Steffensen, G and {\v{Z}}itko, R and Krogstrup, P and Paaske, J and Grove-Rasmussen, K and Nyg{\aa}rd, J},
	journal = {Phys. Rev. Lett.},
	number = {25},
	pages = {257701},
	publisher = {APS},
	title = {Supercurrent in a double quantum dot},
	volume = {121},
	year = {2018},
	doi = {10.1103/PhysRevLett.121.257701}}

@article{droste2012josephson,
	author = {Droste, Stephanie and Andergassen, Sabine and Splettstoesser, Janine},
	journal = {J. Phys.: Condens. Matter},
	number = {41},
	pages = {415301},
	publisher = {IOP Publishing},
	title = {Josephson current through interacting double quantum dots with spin-orbit coupling},
	volume = {24},
	year = {2012},
	doi = {10.1088/0953-8984/24/41/415301}}

@article{debnath2024gate,
	author = {Debnath, Debika and Dutta, Paramita},
	journal = {Phys. Rev. B},
	number = {17},
	pages = {174511},
	publisher = {APS},
	title = {{Gate-tunable Josephson diode effect in Rashba spin-orbit coupled quantum dot junctions}},
	volume = {109},
	year = {2024},
	doi = {10.1103/PhysRevB.109.174511}}

@article{recher2001andreev,
	author = {Recher, Patrik and Sukhorukov, Eugene V and Loss, Daniel},
	journal = {Phys. Rev. B},
	number = {16},
	pages = {165314},
	publisher = {APS},
	title = {{Andreev tunneling, Coulomb blockade, and resonant transport of nonlocal spin-entangled electrons}},
	volume = {63},
	year = {2001},
	doi = {10.1103/PhysRevB.63.165314}}

@article{wang2022singlet,
	author = {Wang, Guanzhong and Dvir, Tom and Mazur, Grzegorz P. and Liu, Chun-Xiao and van Loo, Nick and ten Haaf, Sebastiaan L. D. and Bordin, Alberto and Gazibegovic, Sasa and Badawy, Ghada and Bakkers, Erik P. A. M. and Wimmer, Michael and Kouwenhoven, Leo P.},
	doi = {10.1038/s41586-022-05352-2},
	journal = {Nature},
	number = {7940},
	pages = {448--453},
	title = {Singlet and triplet {Cooper} pair splitting in hybrid superconducting nanowires},
	volume = {612},
	year = {2022}}

@article{wang2023triplet,
	author = {Wang, Qingzhen and ten Haaf, Sebastiaan L. D. and Kulesh, Ivan and Xiao, Di and Thomas, Candice and Manfra, Michael J. and Goswami, Srijit},
	doi = {10.1038/s41467-023-40551-z},
	journal = {Nat. Commun.},
	number = {1},
	pages = {4876},
	title = {Triplet correlations in {Cooper} pair splitters realized in a two-dimensional electron gas},
	volume = {14},
	year = {2023}}

@article{vzonda2023generalized,
	author = {{\v{Z}}onda, Martin and Zalom, Peter and Novotn{\`y}, Tom{\'a}{\v{s}} and Loukeris, Georgios and B{\"a}tge, Jakob and Pokorn{\`y}, Vladislav},
	journal = {Phys. Rev. B},
	number = {11},
	pages = {115407},
	publisher = {APS},
	title = {{Generalized atomic limit of a double quantum dot coupled to superconducting leads}},
	volume = {107},
	year = {2023},
	doi = {10.1103/PhysRevB.107.115407}}

@article{choi2001double,
	author = {Choi, Mahn-Soo and Bruder, Ch and Loss, Daniel},
	journal = {Phys. Rev. B},
	number = {20},
	pages = {13569},
	publisher = {APS},
	title = {{Spin-dependent Josephson current through double quantum dots and measurement of entangled electron states}},
	volume = {62},
	year = {2000},
	doi = {10.1103/PhysRevB.62.13569}}

@article{ando2020observation,
	author = {Ando, Fuyuki and Miyasaka, Yuta and Li, Tian and Ishizuka, Jun and Arakawa, Tomonori and Shiota, Yoichi and Moriyama, Takahiro and Yanase, Youichi and Ono, Teruo},
	doi = {10.1038/s41586-020-2590-4},
	journal = {Nature},
	number = {7821},
	pages = {373--376},
	title = {Observation of superconducting diode effect},
	volume = {584},
	year = {2020}}

@article{davydova2022universal,
	author = {Davydova, Margarita and Prembabu, Saranesh and Fu, Liang},
	doi = {10.1126/sciadv.abo0309},
	journal = {Sci. Adv.},
	number = {23},
	pages = {eabo0309},
	title = {Universal {Josephson} diode effect},
	volume = {8},
	year = {2022}}

@article{zhang2022general,
	author = {Zhang, Yi and Gu, Yuhao and Li, Pengfei and Hu, Jiangping and Jiang, Kun},
	doi = {10.1103/PhysRevX.12.041013},
	journal = {Phys. Rev. X},
	number = {4},
	pages = {041013},
	title = {General Theory of {Josephson} Diodes},
	volume = {12},
	year = {2022}}

@article{nadeem2023superconducting,
	author = {Nadeem, Muhammad and Fuhrer, Michael S and Wang, Xiaolin},
	journal = {Nat. Rev. Phys.},
	number = {10},
	pages = {558--577},
	publisher = {Nature Publishing Group UK London},
	title = {The superconducting diode effect},
	volume = {5},
	year = {2023},
	doi = {10.1038/s42254-023-00632-w}}

@article{chi2024supercurrent,
	author = {Chi, Feng and Shen, Yaohong and Gao, Yumei and Liu, Jia and Fu, Zhenguo and Yi, Zichuan and Liu, Liming},
	journal = {Materials},
	number = {18},
	pages = {4497},
	publisher = {MDPI},
	title = {{Supercurrent and Superconducting Diode Effect in Parallel Double Quantum Dots with Rashba Spin-Orbit Interaction}},
	volume = {17},
	year = {2024},
	doi = {10.3390/ma17184497}}

@article{pan2006control,
	author = {Pan, Hui and Lin, Tsung-Han},
	journal = {Phys. Rev. B},
	number = {23},
	pages = {235312},
	publisher = {APS},
	title = {Control of the supercurrent through a parallel-coupled double quantum dot system},
	volume = {74},
	year = {2006},
	doi = {10.1103/PhysRevB.74.235312}}

@article{sun2005quantum,
	author = {Sun, Qing-Feng and Wang, Jian and Guo, Hong},
	journal = {Phys. Rev. B},
	number = {16},
	pages = {165310},
	publisher = {APS},
	title = {{Quantum transport theory for nanostructures with Rashba spin-orbital interaction}},
	volume = {71},
	year = {2005},
	doi = {10.1103/PhysRevB.71.165310}}

@article{sun2006bias,
	author = {Sun, Qing-Feng and Xie, XC},
	journal = {Phys. Rev. B},
	number = {23},
	pages = {235301},
	publisher = {APS},
	title = {{Bias-controllable intrinsic spin polarization in a quantum dot: Proposed scheme based on spin-orbit interaction}},
	volume = {73},
	year = {2006},
	doi = {10.1103/PhysRevB.73.235301}}

@article{chi2006spin,
	author = {Chi, Feng and Li, Shu-Shen},
	journal = {J. Appl. Phys.},
	number = {11},
	pages = {113703},
	publisher = {AIP Publishing},
	title = {{Spin-polarized transport through an Aharonov-Bohm interferometer with Rashba spin-orbit interaction}},
	volume = {100},
	year = {2006},
	doi = {10.1063/1.2365379}}

@article{pan2011spin,
	author = {Pan, Hui and Cui, Yimin and Wang, Hailong and Wang, Rongming},
	journal = {J. Appl. Phys.},
	number = {3},
	pages = {033706},
	publisher = {AIP Publishing},
	title = {{Spin-polarized Andreev reflection and spin accumulation in a quantum-dot Aharonov-Bohm interferometer with spin-orbit interaction effects}},
	volume = {110},
	year = {2011},
	doi = {10.1063/1.3611398}}

@article{baumgartner2022rectification,
	author = {Baumgartner, Christian and Fuchs, Lorenz and Costa, Andreas and Reinhardt, Simon and Gronin, Sergei and Gardner, Geoffrey C. and Lindemann, Tyler and Manfra, Michael J. and Faria Junior, Paulo E. and Kochan, Denis and Fabian, Jaroslav and Paradiso, Nicola and Strunk, Christoph},
	journal = {Nat. Nanotechnol.},
	number = {1},
	pages = {39--44},
	publisher = {Nature Publishing Group UK London},
	title = {{Supercurrent rectification and magnetochiral effects in symmetric Josephson junctions}},
	volume = {17},
	year = {2022},
	doi = {10.1038/s41565-021-01009-9}}

@article{pal2022josephson,
	author = {Pal, Banabir and Chakraborty, Anirban and Sivakumar, Pranava K. and Davydova, Margarita and Gopi, Ajesh K. and Pandeya, Avanindra K. and Krieger, Jonas A. and Zhang, Yang and Date, Mihir and Ju, Sailong and Yuan, Noah and Schr{\"o}ter, Niels B. M. and Fu, Liang and Parkin, Stuart S. P.},
	journal = {Nat. Phys.},
	number = {10},
	pages = {1228--1233},
	publisher = {Nature Publishing Group UK London},
	title = {{Josephson diode effect from Cooper pair momentum in a topological semimetal}},
	volume = {18},
	year = {2022},
	doi = {10.1038/s41567-022-01699-5}}

@article{wu2022fieldfree,
	author = {Wu, Heng and Wang, Yaojia and Xu, Yuanfeng and Sivakumar, Pranava K. and Pasco, Chris and Filippozzi, Ulderico and Parkin, Stuart S. P. and Zeng, Yu-Jia and McQueen, Tyrel and Ali, Mazhar N.},
	journal = {Nature},
	number = {7907},
	pages = {653--656},
	publisher = {Nature Publishing Group UK London},
	title = {{The field-free Josephson diode in a van der Waals heterostructure}},
	volume = {604},
	year = {2022},
	doi = {10.1038/s41586-022-04504-8}}

@misc{zhang2026many,
	archiveprefix = {arXiv},
	author = {Zhang, Zelei and Zhai, Jianxiong and Zhang, Yi and Yan, Jiawei},
	eprint = {2603.25558},
	primaryclass = {cond-mat.supr-con},
	title = {{Many-body Josephson diode effect in superconducting quantum interferometers}},
	year = {2026}}

@misc{zhai2026reservoir,
	archiveprefix = {arXiv},
	author = {Zhai, Jianxiong and Zhang, Zelei and Yan, Jiawei},
	eprint = {2608.27213},
	primaryclass = {cond-mat.mes-hall},
	title = {{Reservoir-Engineered Josephson Diode in a Dark Andreev Channel}},
	year = {2026}}

@article{souto2022josephson,
	author = {Souto, Rub{\'e}n Seoane and Leijnse, Martin and Schrade, Constantin},
	doi = {10.1103/PhysRevLett.129.267702},
	journal = {Phys. Rev. Lett.},
	number = {26},
	pages = {267702},
	publisher = {APS},
	title = {{Josephson} diode effect in supercurrent interferometers},
	volume = {129},
	year = {2022}}

@article{takeuchi2025superconducting,
	author = {Takeuchi, Go and Eto, Mikio},
	doi = {10.7566/JPSJ.94.054701},
	journal = {J. Phys. Soc. Jpn.},
	number = {5},
	pages = {054701},
	title = {Superconducting diode effect in double quantum dot device},
	volume = {94},
	year = {2025}}

@article{qi2025nonhermitian,
	author = {Qi, Junjie and Lu, Ming and Liu, Jie and Chen, Chui-Zhen and Xie, X. C.},
	doi = {10.1103/n51c-17pn},
	journal = {Phys. Rev. B},
	number = {6},
	pages = {L060502},
	publisher = {APS},
	title = {Non-{Hermitian} superconducting diode effect},
	volume = {112},
	year = {2025}}

@article{PhysRevB.64.024426,
	author = {Mireles, Francisco and Kirczenow, George},
	issue = {2},
	journal = {Phys. Rev. B},
	month = {Jun},
	numpages = {13},
	pages = {024426},
	publisher = {American Physical Society},
	title = {{Ballistic spin-polarized transport and Rashba spin precession in semiconductor nanowires}},
	volume = {64},
	year = {2001},
	doi = {10.1103/PhysRevB.64.024426}}

@book{bruus2004many,
	author = {Bruus, Henrik and Flensberg, Karsten},
	publisher = {Oxford University Press},
	title = {Many-body quantum theory in condensed matter physics: an introduction},
	year = {2004},
	doi = {10.1093/oso/9780198566335.001.0001}}

@article{janis2021manybodyperturbation,
	author = {Jani{\v{s}}, V{\'a}clav and Yan, Jiawei},
	doi = {10.1103/PhysRevB.103.235163},
	issue = {23},
	journal = {Phys. Rev. B},
	month = {Jun},
	numpages = {18},
	pages = {235163},
	publisher = {American Physical Society},
	title = {Many-body perturbation theory for the superconducting quantum dot: Fundamental role of the magnetic field},
	url = {https://link.aps.org/doi/10.1103/PhysRevB.103.235163},
	volume = {103},
	year = {2021}}

\end{document}